\documentclass[10pt]{article}
\usepackage{graphicx}
\usepackage{dcolumn}
\usepackage{bm,color}
\usepackage{amsmath, latexsym, amssymb, amscd, amsfonts, amsthm, epsfig, mathrsfs, graphicx, url,verbatim}
\usepackage[english]{babel}
\usepackage[braket]{qcircuit}

\DeclareFixedFont{\sfracFont}{U}{euf}{b}{n}{7pt}
\newtheorem{theorem}{Theorem}

\newtheorem{definition}{Definition}

\newtheorem{remark}{Remark}

\newtheoremstyle{mytheo}
  {16pt}
  {0pt}
  {}
  {}
  {\bfseries}
  {:}
  {.5em}
  {}

\theoremstyle{mytheo}

\begin{document}
\title{A convergence theorem for quantum feedback networks}

\author{Luc Bouten}

\maketitle

\begin{abstract}
This paper shows that strong (or equivalently in our setting: weak) convergence of a sequence of 
unitary cocycles, e.g.\ the solutions of a sequence of quantum stochastic 
differential equations, to a unitary limit cocycle can be lifted to strong 
convergence of the network dynamics, uniformly on compact time intervals. 
In particular this allows adiabatic elimination results for individual 
components to be lifted to the level of quantum feedback networks.
The proof relies 
on a recent alternative definition of quantum feedback 
networks using the so-called braid map to connect output 
and input channels of the network.
\end{abstract}

\section{Introduction}

A first attempt at providing a rigorous definition of the dynamics of 
a quantum feedback network was made by Gough and James \cite{GoJ09b}, 
building on earlier work by \cite{HuP84, GC84, Gar93, Car93a, YaK03a, YaK03b}.
Gough and James define the dynamics of a quantum feedback network through its Hamiltonian, 
which they take to be the sum of all Chebotarev-Gregoratti Hamiltonians 
\cite{Che97, Gre01} of the sub-components, creating inner lines by 
connecting inputs to outputs, and gathering all boundary conditions of 
the sub-components to define the domain of the network Hamiltonian.
However, Gough and James leave the essential self-adjointness of this Hamiltonian open 
as a conjecture \cite[Conjecture 11]{GoJ09b}.

It is not clear if a self-adjoint extension exists, and if it exists whether it 
is unique \cite[Conjecture 11]{GoJ09b}. Apart from the ambiguity in the definition of the main object 
of the theory, the Hamiltonian is quite a difficult and unwieldy object from 
the point of view of analysis. An alternative definition of a quantum 
feedback network was provided in \cite{BoG26} when developing a discretisation 
theory for quantum feedback networks. This alternative definition 
is formulated at the level of the cocycle which is periodically interrupted by swapping 
the outputs of the connected channels with their corresponding inputs. This is implemented by a unitary map: 
the so-called braid map. 

This paper is part of a program to strengthen the mathematical foundations 
of the quantum feedback network theory. The braid map is central to this. So 
far this has led to: 1.~A rigorous definition of quantum feedback networks using the braid map \cite{BoG26},
2.~Recovery of  the series product no longer depending on the open 
conjecture \cite{Bou26}, 3.~A discretisation theory has been developed \cite{BoG26},
4.~The definition has been enlarged to networks with unbounded coefficients, provided 
the associated cocycles exist \cite{BoG26}.

In this paper we add a convergence theorem to this program. If the component 
cocycles of a network converge strongly (or equivalently: weakly) to a unitary cocycle, then the 
dynamics of the connected network converges strongly, uniformly on compact 
time intervals, to the network built from the limit components. This enables us to 
e.g.\ lift adiabatic elimination results from the QSDE theory to the level 
of the connected quantum feedback networks. Note that, although results 
on the connection between adiabatic elimination and feedback reduction 
for quantum networks exist \cite{GNW10, NuG12, CKS17}, the 
convergence of the connected network was until now still left open 
(the convergence was implicitly assumed in \cite{GNW10, NuG12, CKS17}).

In a previous work \cite{BoG26}, 
strong convergence of discrete approximations of the component cocycles was 
shown to imply strong convergence of the corresponding network dynamics, 
uniformly on compact time intervals. 
The proof of this result relies on an iterative argument involving the braid map \cite{BoG26}. 
The purpose of the present paper is to isolate and generalise this argument. 
We show that strong convergence of an arbitrary sequence of unitary cocycles to 
a unitary cocycle on a closed subspace is sufficient to obtain strong convergence, 
uniformly on compact time intervals, of the corresponding network dynamics. 
This generalisation is particularly useful when the limiting cocycle 
acts on a reduced Hilbert space, as is the case in adiabatic elimination.


\section{Quantum feedback networks}

Let $m \ge 1$ be an integer. 
Let $I \subset \mathbb{R}$ be an interval. Let $\mathcal{F}_I$ be the symmetric 
Fock space over $L^2(I; \mathbb{C}^m)$, i.e.\
$$
\mathcal{F}_I = \mathbb{C}\oplus \bigoplus_{n= 1}^\infty L^2(I; \mathbb{C}^m)^{\otimes_s n}.
$$ 
We use the shorthand $\mathcal{F}$ for $\mathcal{F}_{\mathbb{R}}$. 
Note that $\mathcal{F} = \mathcal{F}_{(-\infty, t ]}\otimes \mathcal{F}_{(t,\infty)}$
in a canonical way, see \cite{Par92}.
Let $\theta_t$ be the \emph{left shift} on $L^2(\mathbb{R}; \mathbb{C}^m)$, i.e.\
$$
\theta_t(f)(x) = f(x+t)\ \ \ \  \mbox{for all}\ x \in \mathbb{R}.
$$
Denote by $\Theta_t: \mathcal{F} \to \mathcal{F}$ 
the second quantisation of the map $\theta_t$.
Let $\mathcal{H}$ be a separable Hilbert space.

\begin{definition}
A {\bf unitary cocycle with respect to the shift} 
is a family of unitary maps $\{U_t\}_{t\ge0}$ on $\mathcal{H}\otimes \mathcal{F}$ such that 
\begin{enumerate}
\item 
$\{U_t\}_{t\ge0}$ is {\bf adapted}, i.e.\ $U_t$ acts non-trivially only on 
$\mathcal{H}\otimes \mathcal{F}_{[0,t]}$, as the
identity on $\mathcal{F}_{(-\infty, 0)}$, and as the identity on 
$\mathcal{F}_{(t, \infty)}$ for every $t \ge 0$, where we have decomposed $\mathcal{H}\otimes \mathcal{F}$ 
as $\mathcal{F}_{(-\infty,0)}\otimes\big( \mathcal{H}\otimes \mathcal{F}_{[0,t)}\big)\otimes \mathcal{F}_{[t,\infty)}$.
\item
$\{U_t\}_{t\ge 0}$ satisfies the {\bf cocycle identity}, i.e.
$$
U_{s+t} = \Theta_t^* U_s\Theta_t U_t, \qquad \forall t,s \ge 0.
$$ 
\item
$\{U_t\}_{t\ge0}$ is {\bf strongly continuous} in $t$, i.e.\ $\lim_{s \to t} U_s\psi = U_t\psi$ 
for all $\psi \in \mathcal{H}\otimes\mathcal{F}$ and $t \ge 0$.
\end{enumerate} 
\end{definition}

The Fock space $\mathcal{F}$ consists of $m$ channels. 
The free evolution of the channels is given by the left 
shift. The free evolution is perturbed by the cocycles, i.e.\ 
in the situation where a network has no connections yet, the 
time evolution is given by
\begin{equation}\label{definition Uhat}
\hat{U}_t =  \left\{ \begin{array}{ll}
 \Theta_t U_t & \mbox{\ \ \ if \ } t \ge 0 \\
 U^*_{-t} \Theta_t & \mbox{\ \ \ if \ } t < 0 
  \end{array}\right. .
\end{equation}
The negative part of the channel then contains the 
output (has already interacted with the system $\mathcal{H}$ and is moving away from it) 
and the positive part of the channel is the input (has not interacted 
with $\mathcal{H}$ yet and is moving towards it).

We will define a map that implements connections between the 
output of a channel to the input of a channel (the same or another channel). 
First we will create some notation.

\begin{definition}
A {\bf connection} $\mathsf{c}$ is a triple $\mathsf{c} = (s, r, \xi)$, 
where $s$ and $r$ are both integers such that $1 \le s,r \le m$ 
and $\xi >0$ is a positive number.  The source $s$ is the output channel 
that will be connected to the input channel (range) $r$ via a line of 
length $\xi$. A {\bf set of connections} $\mathcal{C}$ is a set which has 
connections as its elements, such that 
$$
\mathsf{c}_1 = (s_1,r_1,\xi_1),\, \mathsf{c}_2 = (s_2,r_2,\xi_2) \in \mathcal{C} \implies  s_1 \neq s_2\ \mbox{and}\ r_1 \neq r_2, 
$$
i.e.\ each channel can function at most once as an output and at most once as an input.
\end{definition}

\begin{definition}
A {\bf quantum feedback network} is a 
unitary cocycle $\{U_t\}_{t\ge 0}$ with respect to 
the shift and a set of connections $\mathcal{C}$.
The shortest line length 
in the network is denoted by $\xi_{\text{min}} =
\mbox{min}\big\{ \xi ; \ (s,r,\xi) \in \mathcal{C}\big\}$.
\end{definition}

We will now be concerned with constructing 
the time evolution of a quantum feedback 
network that is connected.  To this end we introduce the 
so-called braid map which will implement the 
connections between outputs and inputs of the 
network. 
The braid map will be defined as a unitary: for a certain 
connection, it swaps what is present in 
the output with what is present in 
the input.  For a certain connection $\mathsf{c} = (s,r,\xi)$ there 
are $4$ mutually exclusive possibilities 
for the $i$th channel:
\begin{enumerate}
\item Channel $i$ is neither the output (source) nor the input (range) of the connection $\mathsf{c}$: $i \neq s$ and $i \neq r$,
\item The connection $\mathsf{c}$ is such that $s \neq r$ and channel $i$ is the input (range), i.e.\ $i =r$,
\item The connection $\mathsf{c}$ is such that $s \neq r$ and channel $i$ is the output (source), i.e.\ $i =s$,
\item The connection $\mathsf{c}$ is such that $s = r$ and channel $i$ is the output (source) and the input (range), i.e.\ $i =s = r$.
\end{enumerate}

\begin{definition} {\bf\cite{BoG26}}\label{definition braid map}
Let $0 < \sigma \le \xi_{\text{min}}$. 
We define a unitary map 
$b_\sigma(\mathsf{c}):\ L^2(\mathbb{R}; \mathbb{C}^m) \to L^2(\mathbb{R}; \mathbb{C}^m)$ 
by defining its vector components 
$\big(b_\sigma (\mathsf{c})f\big)_i$ for $i = 1,\dots, m$.
The $i$th vector component is defined 
according to which of the four possibilities the channel $i$ 
belongs to for the given connection $\mathsf{c}$:
\begin{enumerate}
\item if $i \neq r$ and $i \neq s:\ \forall t \in \mathbb{R}:$ 
\begin{equation*}
\big(b_\sigma (\mathsf{c}) f\big)_ i(t) =  f_i(t),
 \end{equation*}
\item if $i = r \neq s:\ \forall t \in \mathbb{R}:$
\begin{equation*}
\big(b_\sigma (\mathsf{c})f\big)_{r}(t) = f_{s}\big(t-\xi\big)\chi_{[\xi,\, \xi+\sigma )}(t) + f_{r}(t) \chi_{[\xi,\, \xi+\sigma )^c}(t),
\end{equation*}
\item if $i = s \neq r:\ \forall t \in \mathbb{R}:$
\begin{equation*}
\big(b_\sigma (\mathsf{c})f\big)_{s}(t) = f_{r}\big(t + \xi\big)\chi_{[0,\sigma )}(t) + f_{s}(t)\chi_{[0,\sigma )^c}(t),
\end{equation*}
\item if $i = s= r:\ \forall t \in \mathbb{R}:$
\begin{equation*}\begin{split}
\big(b_\sigma& (\mathsf{c})f\big)_i(t) =  f_i\big(t-\xi\big)\chi_{[\xi,\, \xi+\sigma )}(t) + f_i\big(t + \xi\big)\chi_{[0,\sigma )}(t)\\
&+\,  f_i(t)\Big(\chi_{(-\infty,0)}(t) + \chi_{[\sigma , \xi)}(t)  + \chi_{[\xi+\sigma , \infty)}(t) \Big).
\end{split}\end{equation*}
\end{enumerate}
Note that $b_\sigma (\mathsf{c})$ is a unitary map on $L^2(\mathbb{R}; \mathbb{C}^m)$ and that $b_\sigma (\mathsf{c}_1)$ commutes with $b_\sigma (\mathsf{c}_2)$ for all $\mathsf{c}_1, \mathsf{c}_2 \in \mathcal{C}$. We 
define the \textbf{one-particle braid map} on $L^2(\mathbb{R}; \mathbb{C}^m)$ as
\begin{equation*}
b_\sigma  = \prod_{\mathsf{c}\in \mathcal{C}} b_\sigma  (\mathsf{c}) .
\end{equation*}
Furthermore, we may include the $\sigma =0$ case by taking $b_0$ to be the identity map on $ L^2(\mathbb{R}; \mathbb{C}^m)$. 
For $0\le \sigma \le \xi_{\text{min}}$, let $B_\sigma : \mathcal{F} \to \mathcal{F}$ be the second-quantisation of $b_\sigma $, and this defines a unitary. We call $B_\sigma $ the \textbf{braid map}. We extend $B_\sigma $ to $\mathcal{H}\otimes \mathcal{F}$, by ampliation with the identity on $\mathcal{H}$.
\end{definition}

For $z \in \mathbb{R}$, we shall denote by $\lfloor z\rfloor$ 
the floor of $z$, i.e., the largest integer less
than or equal to $z$.

\begin{definition}{\bf \cite{BoG26}}\label{definition time evolution network}
Let $0 < \sigma \le \xi_{\text{min}}$. We define a non-adapted unitary cocycle $\mathcal{U}_t$  on 
$\mathcal{H}\otimes \mathcal{F}$ by
\begin{equation*}
\mathcal{U}_t = \Theta_{\lfloor \tfrac{t}{\sigma } \rfloor \sigma }^* B_{t- \lfloor \tfrac{t}{\sigma } \rfloor \sigma }  U_{t- \lfloor \tfrac{t}{\sigma } \rfloor \sigma } \Theta_{\lfloor \tfrac{t}{\sigma } \rfloor \sigma }\overleftarrow{\prod_{i = 0}^{\lfloor \tfrac{t}{\sigma } \rfloor-1}}\Theta_{i\sigma }^* B_\sigma   U_\sigma  \Theta_{i\sigma }, 
\end{equation*}
where the product is the identity $I$ if $\lfloor \tfrac{t}{\sigma } \rfloor <1$.
Note that the definition of $\mathcal{U}_t$ does not depend 
on which $\sigma  \in (0,\xi_{\text{min}}]$ has been used.
Note that $\mathcal{U}_t$ is the non-adapted cocycle that governs the 
{\bf time evolution of the connected network}.
\end{definition}

The physical time evolution 
of the network is given by the following one-parameter group of unitaries
\begin{equation}
\label{definition CalUhat}
\hat{\mathcal{U}}_t =  \left\{ \begin{array}{ll}
 \Theta_t \mathcal{U}_t & \mbox{\ \ \ if \ } t \ge 0 \\
 \mathcal{U}^*_{-t} \Theta_t & \mbox{\ \ \ if \ } t < 0 
  \end{array}\right. .
\end{equation}


\section{Convergence theorem}

\begin{theorem}\label{thm main result}
Let $\mathcal{H}_0 \subset \mathcal{H}$ be 
a closed Hilbert subspace of $\mathcal{H}$. 
Let $\{U_t\}_{t\ge 0}$ be a unitary cocycle with respect to the shift 
on $\mathcal{H}_0\otimes\mathcal{F}$.
Let $\mathcal{C}$ be a set of connections. 
Let $\{U_t^{(k)}\}_{t \ge 0}$ be a sequence
of unitary cocycles with respect to the shift 
on $\mathcal{H}\otimes \mathcal{F}$.  
Suppose that for all $t \ge 0$
$$
  \lim_{k \to \infty}\left\|U^{(k)}_t\psi - U_t\psi \right\| = 0, \qquad \qquad \forall \psi \in \mathcal{H}_0\otimes \mathcal{F},  
$$
then, for all $T \ge 0$
$$
\lim_{k\to \infty} \sup_{t\in [0,T]}\left\|\mathcal{U}^{(k)}_t\psi - \mathcal{U}_t\psi \right\| = 0, \qquad \qquad \forall \psi \in \mathcal{H}_0\otimes \mathcal{F}, 
$$
where $\mathcal{U}^{(k)}_t$ and $\mathcal{U}_t$ are the 
network dynamics (with connections given by $\mathcal{C}$) 
obtained from $U^{(k)}_t$ and $U_t$ via Definition 
\ref{definition time evolution network}, respectively.
\end{theorem}

\begin{proof}
Let $0 < \sigma \le \xi_{\text{min}}$. Definition \ref{definition time evolution network}
leads to:
\begin{equation}\begin{split}\label{eq comparison}
& \mathcal{U}_t = \Theta_{\lfloor \tfrac{t}{\sigma } \rfloor \sigma }^* B_{t- \lfloor \tfrac{t}{\sigma } \rfloor \sigma }  U_{t- \lfloor \tfrac{t}{\sigma } \rfloor \sigma } 
\Big(\Theta_{\sigma } B_\sigma   U_\sigma\Big)^{\lfloor \tfrac{t}{\sigma } \rfloor},\\
& \mathcal{U}^{(k)}_t = \Theta_{\lfloor \tfrac{t}{\sigma } \rfloor \sigma }^* B_{t- \lfloor \tfrac{t}{\sigma } \rfloor \sigma }  U^{(k)}_{t- \lfloor \tfrac{t}{\sigma } \rfloor \sigma } 
\Big(\Theta_{\sigma } B_\sigma   U^{(k)}_\sigma\Big)^{\lfloor \tfrac{t}{\sigma } \rfloor}.
\end{split}\end{equation}

We first turn to 
the following intermediate result, which we will repeatedly use 
in the proof.

Let $\varphi \in \mathcal{H}_0\otimes\mathcal{F}$ and $\varphi_k \in \mathcal{H}\otimes\mathcal{F}$
be such that $\varphi_k\xrightarrow{k\to\infty} \varphi$. 
Note that then we have for all $\gamma \ge 0$
\begin{equation}\begin{split}\label{eq convergence Utkphik}
\left\|U_\gamma^{(k)}\varphi_k -U_\gamma\varphi\right\|{ } &= \left\|U_\gamma^{(k)}\varphi_k  -U_\gamma\varphi  + U_\gamma^{(k)}\varphi -U_\gamma^{(k)}\varphi\right\| \\
                                    &\le \left\|U_\gamma^{(k)}(\varphi_k-\varphi)\right\| + \left\|(U_\gamma^{(k)}-U_\gamma)\varphi\right\| =  \left\|\varphi_k-\varphi\right\| + \left\|(U_\gamma^{(k)}-U_\gamma)\varphi\right\| \xrightarrow{k\to\infty} 0.
\end{split}\end{equation}

We now return to the proof. Let $\psi \in \mathcal{H}_0\otimes\mathcal{F}$.
We keep Eqn \eqref{eq comparison} in mind and define: 
$\varphi := \Theta_{\sigma } B_\sigma   U_\sigma\psi$ and 
$\varphi_k : = \Theta_{\sigma } B_\sigma   U^{(k)}_\sigma\psi$. 
Due to the unitarity of $B_\sigma$ 
and $\Theta_\sigma$, we have $\varphi_k\xrightarrow{k\to\infty} \varphi$.
Due to the intermediate result of Eqn \eqref{eq convergence Utkphik}, where we take $\gamma=\sigma$, and the unitarity of  
$B_\sigma$ and $\Theta_\sigma$, we then find
$$
\left\|\Theta_{\sigma } B_\sigma   U^{(k)}_\sigma\varphi_k- \Theta_{\sigma } B_\sigma   U_\sigma\varphi\right\| \xrightarrow{k\to\infty} 0.
$$
We can now redefine: $\varphi := (\Theta_{\sigma } B_\sigma   U_\sigma)^2\psi$ and 
$\varphi_k : = (\Theta_{\sigma } B_\sigma   U^{(k)}_\sigma)^2\psi$ and repeat the 
above reasoning with these new vectors. 
Iterating the above procedure finitely  many times, with
$\gamma = t- \lfloor \tfrac{t}{\sigma } \rfloor \sigma$ 
in the last iteration step, we find: 
$$
\lim_{k\to \infty} \left\|\mathcal{U}^{(k)}_t\psi - \mathcal{U}_t\psi \right\| = 0, \qquad \qquad \forall \psi \in \mathcal{H}_0\otimes \mathcal{F}.
$$
Note that $\{\hat{\mathcal{U}}^{(k)}_t\}_{t \in \mathbb{R}}$ and 
$\{\hat{\mathcal{U}}_t\}_{t\in \mathbb{R}}$ (see Eqn \eqref{definition CalUhat}) 
are one-parameter groups of unitaries. Due to the unitarity of the shift $\Theta_t$,
we immediately find 
$$
\lim_{k\to \infty} \left\|\hat{\mathcal{U}}^{(k)}_t\psi - \hat{\mathcal{U}}_t\psi \right\| = 0, \qquad \qquad \forall \psi \in \mathcal{H}_0\otimes \mathcal{F}.
$$

For one-parameter groups that is equivalent to (see e.g.\ \cite[Ch.~1 Thm 6.1 (b) $\Rightarrow$ (a)]{KuE86} ): for all $T > 0$
$$
\lim_{k\to \infty} \sup_{t\in [0,T]}\left\|\hat{\mathcal{U}}^{(k)}_t\psi - \hat{\mathcal{U}}_t\psi \right\| = 0, \qquad \qquad \forall \psi \in \mathcal{H}_0\otimes \mathcal{F}.
$$
The Theorem now follows from the unitarity of $\Theta_t$.
\end{proof}

\begin{remark}
Let $U^{(k)}$ be a sequence of unitaries on a Hilbert space $\mathbb{H}$ and let $U$ be a unitary on
a closed subspace $\mathbb{H}_0$ of $\mathbb{H}$. In this case strong convergence and weak convergence 
of $U^{(k)}$ to $U$ on $\mathbb{H}_0$ are equivalent. Indeed, assume weak convergence 
$$
\lim_{k \to \infty} \left\langle \varphi,\, U^{(k)} \psi\right\rangle = \langle \varphi,\, U \psi\rangle \qquad \qquad \forall \varphi, \psi \in \mathbb{H}_0. 
$$
Note that 
\begin{equation*}\begin{split}
\left\| \left(U^{(k)}-U\right)\psi\right\|^2 & { } = \left\langle \left(U^{(k)}-U\right)\psi,\, \left(U^{(k)}- U\right)\psi\right\rangle =\\
& { }=\left\langle U^{(k)}\psi,\, U^{(k)}\psi\right\rangle + \left\langle U\psi,\, U\psi\right\rangle  - 2 \mbox{Re}\left( \left\langle U\psi,\,  U^{(k)}\psi\right\rangle\right) = \\
& { } = 2 \left(\|\psi\|^2-\mbox{Re}\left( \left\langle U\psi,\,  U^{(k)}\psi\right\rangle\right)\right) \xrightarrow{k\to\infty} 0, 
\end{split}\end{equation*}
where in the last step we used the weak convergence with $\varphi = U\psi$. This means that weak 
convergence implies strong convergence. The converse is trivial.
\end{remark}

We now immediately have an equivalent way to state Theorem \ref{thm main result}:
\begin{theorem}\label{thm main result equivalent}
Let $\mathcal{H}_0 \subset \mathcal{H}$ be 
a closed Hilbert subspace of $\mathcal{H}$. 
Let $\{U_t\}_{t\ge 0}$ be a unitary cocycle with respect to the shift 
on $\mathcal{H}_0\otimes\mathcal{F}$.
Let $\mathcal{C}$ be a set of connections. 
Let $\{U_t^{(k)}\}_{t \ge 0}$ be a sequence
of unitary cocycles with respect to the shift 
on $\mathcal{H}\otimes \mathcal{F}$.  
Suppose that for all $t \ge 0$
$$
  \lim_{k \to \infty}\left\langle \varphi,\, U^{(k)}_t\psi \right\rangle = \left\langle \varphi,\, U_t\psi \right\rangle, \qquad \qquad \forall \varphi,\psi \in \mathcal{H}_0\otimes \mathcal{F},  
$$
then, for all $T \ge 0$
$$
\lim_{k\to \infty} \sup_{t\in [0,T]}\left\|\mathcal{U}^{(k)}_t\psi - \mathcal{U}_t\psi \right\| = 0, \qquad \qquad \forall \psi \in \mathcal{H}_0\otimes \mathcal{F}, 
$$
where $\mathcal{U}^{(k)}_t$ and $\mathcal{U}_t$ are the 
network dynamics (with connections given by $\mathcal{C}$) 
obtained from $U^{(k)}_t$ and $U_t$ via Definition 
\ref{definition time evolution network}, respectively.
\end{theorem}


\section{Discussion}

Usually, in applications, the network has more structure in the sense 
that it is built up from different components. This means the cocycle 
has additional structure: if there are $p$ components then 
the cocycle is a tensor product of $p$ individual cocycles each 
on their own Hilbert space $\mathcal{H}_i\otimes\mathcal{F}_i,\ i =1,\ldots,p$
and potentially each with their own closed subspaces $\mathcal{H}_{0,i}$ on 
which the limit cocycle lives. That is, we have
\begin{equation*}\begin{split}
&U_t = U_{1,t}\otimes U_{2,t}\otimes \ldots \otimes U_{p, t}\\
&U^{(k)}_t = U^{(k)}_{1,t}\otimes U^{(k)}_{2,t}\otimes \ldots \otimes U^{(k)}_{p, t}. 
\end{split}\end{equation*}
Note that strong convergence of each component cocycle immediately 
leads to strong convergence of the tensor product cocycle representing 
the complete network without connections. Theorem \ref{thm main result} 
then lifts this convergence to the connected quantum feedback network.

Furthermore, usually in the physics literature, 
the cocycles are given as solutions 
to quantum stochastic differential equations in the 
sense of \cite{HuP84}. This provides even more structure 
to these objects and a rich convergence theory exists \cite{BoS08, BHS08}.

An important application of Theorem \ref{thm main result} is the transfer 
of adiabatic elimination results to the level of quantum feedback networks. 
In particular, the strong convergence results for quantum stochastic 
differential equations established in \cite{BoS08, BHS08} can be applied 
to individual components of a network. When the limiting cocycles 
act on reduced Hilbert spaces, Theorem \ref{thm main result} 
allows us to lift this convergence to the connected network. 
Consequently, the dynamics of a network of systems 
undergoing adiabatic elimination converges strongly, 
uniformly on compact time intervals, to the dynamics of 
the network constructed from the reduced component 
systems, provided the hypotheses of the respective convergence 
results are satisfied.


\bibliography{convergence_SLH}
\end{document}